\documentclass[pdflatex,sn-nature,iicol]{sn-jnl}
\usepackage{graphicx}
\usepackage{amsmath,amssymb,amsfonts}
\usepackage[title]{appendix}
\usepackage{xcolor}
\usepackage{braket}

\begin{document}

\title[GHZ-state distillation with parity checks]{Multipartite GHZ-state distillation with parity checks}

\author*[1,2,3,4]{\fnm{\'Aron} \sur{Rozgonyi}}\email{aron.rozgonyi@pqi.pt}
\author[3]{\fnm{G\'abor} \sur{Sz\'echenyi}}
\author[4]{\fnm{Orsolya} \sur{K\'alm\'an}}
\author[4]{\fnm{Tam\'as} \sur{Kiss}}

\affil*[1]{\orgname{PQI -- Portuguese Quantum Institute}, \orgaddress{\country{Portugal}}}
\affil[2]{\orgdiv{Physics of Information and Quantum Technologies Group}, \orgname{Centro de F\'isica e Engenharia de Materiais Avan\c{c}ados (CeFEMA)}, \orgaddress{\country{Portugal}}}
\affil[3]{\orgdiv{Department of Materials Physics}, \orgname{ELTE E\"otv\"os Lor\'and University}, \orgaddress{\city{Budapest}, \postcode{H-1117}, \country{Hungary}}}
\affil[4]{\orgname{HUN--REN Wigner Research Centre for Physics}, \orgaddress{\city{Budapest}, \postcode{H-1525}, \country{Hungary}}}

\abstract{We present a two-step protocol for distilling $N$-qubit Greenberger--Horne--Zeilinger (GHZ) states using local operations, classical communication, and postselection. Each cycle consists of two complementary subprotocols, CNOT-X and CNOT-H, which compare the $Z$-type and $X$-type stabilizer syndromes of two input copies. The first eliminates first-order errors outside the logical GHZ subspace, and the second suppresses the remaining logical errors, so that a cycle reduces a weak perturbation of strength $\varepsilon$ to $\mathcal{O}(\varepsilon^2)$. For global white noise, increasing $N$ lowers the threshold fidelity, raises the tolerable noise strength, and accelerates convergence, because random noise must satisfy a growing number of independent parity constraints. For GHZ-diagonal inputs, accepting all stabilizer-compatible outcomes yields the same output state as accepting a single outcome, while reducing the number of input copies by a factor of $2^N$ per cycle with quantum memories. In contrast, single-outcome postselection can be advantageous for other inputs, such as amplitude-imbalanced GHZ states.}

\maketitle

\section{Introduction}

Genuine multipartite entanglement is an important resource for quantum secret sharing~\cite{HBB99}, conference key agreement~\cite{MGKB20}, anonymous transmission~\cite{CW05}, as well as distributed sensing and clock networks~\cite{Komar14}.
The $N$-qubit Greenberger--Horne--Zeilinger (GHZ) state serves as a central resource for these applications in quantum networks~\cite{WEH18}.
Distributed three-party GHZ states have been demonstrated using solid-state qubits~\cite{Pompili21}, atomic-ensemble memories~\cite{Jing19}, and trapped-ion memories~\cite{Goetting26}. Larger registers have been prepared on superconducting processors~\cite{Song19,Bao24,JA25}, Rydberg arrays~\cite{Omran19}, and trapped ions~\cite{Moses23}.
Imperfect preparation and transmission limit the fidelity achievable in practical applications. States assembled from imperfect links or distributed through noisy channels are typically mixed, and their multipartite coherence is susceptible to local errors. Therefore, enhancing the fidelity delivered is essential to fully exploit these resources.

Entanglement distillation converts multiple copies of weakly entangled states into fewer, higher-fidelity copies using local operations and classical communication (LOCC). Recurrence protocols iteratively sacrifice pairs of noisy entangled states to probabilistically increase the fidelity of the retained states, while hashing and breeding protocols process large ensembles collectively to extract a finite asymptotic yield of high-fidelity entanglement. Recurrence protocols achieve entanglement purification using relatively low-complexity circuits, but they probabilistically discard input pairs, making the resource cost per successfully distilled pair an important consideration alongside achievable fidelity. Bipartite purification and purified state concentration are established approaches~\cite{BBPSSW96,DEJMPS96,BBPS96}. Multipartite advances include GHZ recurrence~\cite{MPPVK98}, optimal single-copy pure-GHZ distillation~\cite{AJDV00}, graph- and stabilizer-state purification~\cite{DAB03,ADB05,KMBD06,GKV06}, multipartite hashing~\cite{MS02,HDD06}, and higher-dimensional protocols~\cite{CLLL07}. Complementary measurements can circumvent local depolarization and address non-stabilizing targets~\cite{MB05}. Collectively, these methods link multipartite cryptography under noise~\cite{CL07} with quantum error correction~\cite{DB07}.

Our methodology is based on a specific structural choice of single measurement-outcome filtering. Applying a quantum-XOR operation to identical copies, followed by selective measurement, results in a squaring in the entry way, $\rho_{ij}\mapsto\rho_{ij}^2$, prior to normalization~\cite{BHG98}. When implemented locally on entangled pairs, this approach yields a purification scheme, and generalized XOR gates extend this concept to qudits~\cite{ADGJ01}. In contrast, protocols that accept multiple outcomes do not retain this property. Such protocols transform a pure input into a mixed state, thereby introducing noise that must subsequently be removed. For instance, this occurs during the twirling step in the recurrence protocol~\cite{BBPSSW96} and through the acceptance of two outcomes in another purification protocol~\cite{DEJMPS96}.

Conditional squaring also connects purification to nonlinear dynamics. In single-complex-parameter settings, pure-state evolution is a rational map on the Riemann sphere, admitting measurement-induced chaos~\cite{KJAV06}, fractal attraction basins~\cite{KVTGJA11}, and realizations of general rational maps~\cite{GKJ16}. Subsequent work explored Julia-set-based state discrimination~\cite{KK18}, purity-controlled transitions~\cite{MJKK19}, higher-order fixed points~\cite{PKJK22}, robustness to coherent and incoherent errors~\cite{PKJK24}, and ergodic Latt\`es-type dynamics~\cite{PKK26}. 

The present work is the multipartite counterpart of Ref.~\cite{KGJK25}, in which single-outcome protocol has been developed achieving unambiguous Bell-pair concentration and mixed-state distillation with quadratic noise suppression after three iterations. Here we analyze alternating CNOT-X and CNOT-H subprotocols, previously considered for three-qubit GHZ states~\cite{RSKK24,RSKK25}, for arbitrary $N$. Their conditional operations implement odd $Z$-parity and even $X$-parity checks between copies. 
In the stabilizer description, the first round checks the $Z$-type generators $Z_iZ_j$, which also stabilize the bit-flip repetition code with GHZ as its logical $|+\rangle$ state, and confines an arbitrary weak physical perturbation to one logical coefficient at first order; the second round checks $X^{\otimes N}$ and removes it. A complete cycle therefore suppresses the perturbation quadratically. 

The stabilizer picture also identifies the compatible measurement records. The patterns in which the ideal component survives form the subgroup of the GHZ stabilizer group of complementary Pauli type. The GHZ state has one of $X$-type, and $N-1$ $Z$-type independent stabilizer generators, which gives two accepted records in the first round and $2^{N-1}$ in the second.
For GHZ-diagonal states, including global white noise, the two approaches, accepting a single outcome or all compatible branches~\cite{MPPVK98}, give identical normalized outputs. With ideal memories, merging them reduces raw-copy consumption by $2^{kN}$ over $k$ cycles.

The paper is organized as follows. Section~\ref{sec:protocol} defines the
protocol and the nonlinear two-copy map it induces. Section~\ref{sec:stab}
develops the stabilizer description and the perturbative analysis.
Section~\ref{sec:noise} specializes to white noise. Section~\ref{sec:ext}
treats the correctable outcome sets and the resource cost of the two acceptance
rules, and Section~\ref{sec:concl} discusses the results.

\section{Results}
\label{sec:results}

\subsection{Alternating protocol}
\label{sec:protocol}
\begin{figure}[h!]
\centering
\includegraphics[width=\columnwidth]{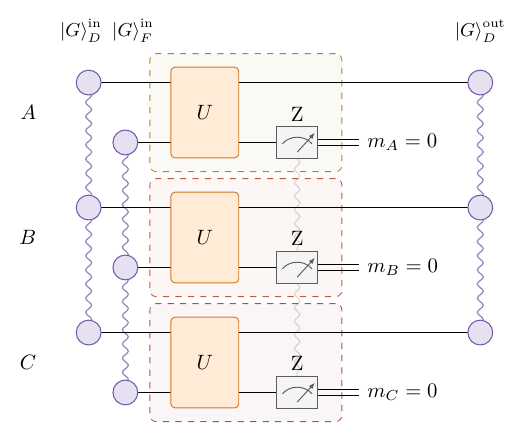} 
\caption{\label{fig:setup} Schematic representation of the protocol for three-qubit GHZ-state distillation. Each distant party applies the same local unitary operation $U$ followed by a local measurement in $Z$ basis. The unmeasured qubits are retained for the next iteration only if all measurement outcomes $m$ are zero, and this condition is verified through classical communication.}
\end{figure}

We consider an ensemble of multipartite quantum states, each prepared identically and distributed among spatially separated parties. For the distant parties, the allowed operations are only local operations and classical communication (LOCC). Our goal is to design a distillation protocol that reduces both coherent and incoherent errors, hence enhancing the entanglement in the multipartite system. The protocol for a three-qubit state, shown schematically in Fig.~\ref{fig:setup}, consists of the following steps.

(1) \textit{Distribution of qubits:}
At each round, two copies of the input density matrix $\rho_{\mathrm{in}}$ are drawn from the ensemble and distributed such that every party receives one qubit from each copy. One copy is designated as the data register, whereas the other serves as an ancillary flag register.

(2) \textit{Local operation:}
Each party applies the same two-qubit unitary operation $U$ to its local qubit pair.

(3) \textit{Measurement:}
The flag qubits are then measured locally in the computational basis.

(4) \textit{Classical communication and post-selection:}
The parties exchange their measurement outcomes through classical communication. The data-qubits are retained only if all of the outcomes are zero. Otherwise, the data register is discarded, and the protocol restarts with a fresh pair of input states.

(5) \textit{Iteration of the procedure:}
After a successful post-selection, the surviving data qubits constitute the output state $\rho_{\mathrm{out}}$, which serves as the input for the next round of the protocol. Therefore, the resource cost grows exponentially with the number of rounds: even if every postselection succeeds, $2^{R}$ initial states are required to implement $R$ rounds.

A single round of the protocol maps the input state $\rho_\textrm{in}$ to an output state $\rho_\textrm{out}$ through a nonlinear transformation determined by the choice of unitary $U$. We denote this nonlinear map by
\begin{equation}
\mathcal{P}_U\left[\rho_\textrm{in}\right]=\rho_\textrm{out}.
\end{equation}

In this work, we focus on the distillation of the $N$-qubit GHZ state,
\begin{equation} \label{ghz_state}
|\mathrm{G}\rangle=\frac{1}{\sqrt{2}}\left(|0\rangle^{\otimes \textrm{N}} + |1\rangle^{\otimes \textrm{N}}\right).
\end{equation}
The initial state is assumed to be a weakly perturbed GHZ state of the form
\begin{equation} \label{error}
\rho_\textrm{in}=\rho_\textrm{G}+\varepsilon M,
\end{equation}
where $\rho_\textrm{G}=|\mathrm{G}\rangle \langle \mathrm{G}|$ denotes the ideal $N$-qubit GHZ state, $\varepsilon\ll 1$ is a small dimensionless parameter quantifying the noise strength, and $M$ is a traceless Hermitian operator characterizing the structure of the perturbation.

\begin{figure}[h!]
\centering
\includegraphics[width=\columnwidth]{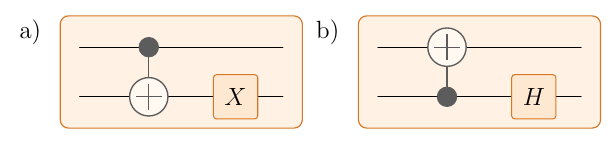}
\caption{\label{fig:alternating} The gate decomposition of the alternating double-iteration protocol. The first round applies the CNOT-X operation, whereas the second round applies the CNOT-H operation. Together, these two consecutive distillation steps eliminate first-order errors and map the noisy input state closer to the ideal GHZ state.}
\end{figure}

To suppress first-order errors, we introduce an alternating two-step distillation protocol in which the CNOT-X and CNOT-H operations are applied in the first and second rounds, respectively. The corresponding quantities are denoted by the ($\mathrm{cxx}$) and ($\mathrm{cxh}$) indices, respectively. A schematic representation of this alternating gate-set is shown in Fig.~\ref{fig:alternating}. The key feature of this protocol is that the two consecutive rounds together cancel out the linear contribution of the noise, yielding 
\begin{equation} \label{eq:condition_alter}
\mathcal{P}_{U_\mathrm{cxh}}\left[\mathcal{P}_{U_\mathrm{cxx}}\left[\rho_\textrm{G}+\varepsilon M\right]\right]=\rho_\textrm{G}+\mathcal{O}(\varepsilon^2).
\end{equation}

\subsection{Parity-check formalism}
\label{sec:stab}

We first recast the individual steps of the protocol in the language of positive operator-valued measures (POVMs).
For the $i$-th party, the local operation corresponding to the measurement outcome $0$ on the flag qubit, after applying a two-qubit unitary operator $U$ to the joint data-flag space, can be described by the POVM element
\begin{equation}\label{E_0i}
E_{0,i}^{U}
=
U^\dagger
\left(
I_{D_i} \otimes |0\rangle\langle 0|_{F_i}
\right)
U,
\end{equation}
where $D_i$ and $F_i$ denote the data and flag qubits of the $i$-th party, respectively. The measurement performed by all $N$ parties is described by the joint POVM element
\begin{equation}
E_0^{U}
=
\bigotimes_{i=1}^{N} E_{0,i}^{U}.
\end{equation}

The probability of obtaining the successful outcome, i.e., outcome $0$ for all flag qubits, is therefore given by
\begin{equation}
p
=
\mathrm{Tr}
\left(
E_0^{U}(\rho_{\mathrm{in}}\otimes\rho_{\mathrm{in}})
\right).
\end{equation}
For brevity, we refer to $p$ as the success probability of the protocol. Conditioned on this successful measurement outcome, the output state of the data qubits is obtained by tracing out the flag subsystem:
\begin{equation}
\rho_{\mathrm{out}}
=\mathcal{P}_U\left[\rho_\textrm{in}\right]=
\frac{
K_0^U(\rho_{\mathrm{in}}\otimes\rho_{\mathrm{in}})K_0^{U\dagger}
}{p}.
\end{equation}
Here $K_0^U=\bigotimes_{i=1}^{N}\bigl(I_{D_i}\otimes\langle 0|_{F_i}\bigr)U$ is the Kraus operator of the accepted record, with $E_0^U=K_0^{U\dagger}K_0^U$. The POVM element fixes the success probability, whereas $ K_0^U$ determines the conditional state.

\subsubsection{Local parity checks of the two subprotocols}

In this section, we show that the POVM element $E_0$ can be interpreted in terms of the parity-check operators that naturally arise in the stabilizer description of the GHZ state. In particular, the two variants of the protocol, corresponding to the two different unitary operators $U_\mathrm{cxx}$ and $U_\mathrm{cxh}$, can be directly associated with parity checks performed in the $Z$ and $X$ bases, respectively. 

We first consider the CNOT-X operation,
\begin{equation}
    U_{\mathrm{cxx}}=(I_{D_i} \otimes X_{F_i})\,\mathrm{CNOT}_{D_i\rightarrow F_i}.
\end{equation}
Substituting this unitary into Eq. (\ref{E_0i}) yields
\begin{equation}
    E_{0,i}^{{\mathrm{cxx}}}=\frac{1}{2}\left(I_{D_i}\otimes I_{F_i}-Z_{D_i}\otimes Z_{F_i}\right).
\end{equation}
The derivation of this expression is provided in Appendix~\ref{app:checkop}.
This POVM element corresponds to an odd $Z$-parity check: the even-parity states $\lvert 00\rangle$ and $\lvert 11\rangle$ are rejected, whereas the odd-parity states $\lvert 01\rangle$ and $\lvert 10\rangle$ are accepted.

We next consider the CNOT-H operation,
\begin{equation}
    U_{\mathrm{cxh}}=(I_{D_i} \otimes H_{F_i})\,\mathrm{CNOT}_{F_i\rightarrow D_i}.
\end{equation}
In this case, the corresponding POVM element takes the form of
\begin{equation}
    E_{0,i}^{{\mathrm{cxh}}}=\frac{1}{2}\left(I_{D_i} \otimes I_{F_i}+X_{D_i}  \otimes X_{F_i}\right).
\end{equation}
Thus, $E_{0,i}^{\mathrm{cxh}}$ corresponds to an even $X$-parity check: the odd-parity states $\lvert -+\rangle$ and $\lvert +-\rangle$ are rejected, whereas the even-parity states $\lvert ++\rangle$ and $\lvert --\rangle$ are accepted. Here, $\lvert +\rangle$ and $\lvert -\rangle$ denote the eigenstates of the Pauli-$X$ operator.

For an $N$-site system, these local operations extend to the global parity projectors
\begin{align}
    E_0^{\mathrm{cxx}}&=\bigotimes_{i=1}^{N} \frac{1}{2}\left(I_{D_i}\otimes I_{F_i}-Z_{D_i} \otimes Z_{F_i}\right),\label{eq:projectorZ} \\
    E_0^{\mathrm{cxh}}&=\bigotimes_{i=1}^{N} \frac{1}{2}\left(I_{D_i} \otimes I_{F_i}+X_{D_i} \otimes X_{F_i}\right).\label{eq:projectorX}
\end{align}
Accordingly, the full two-round filtering procedure is described by two successive protocol iterations associated with $E_0^{\mathrm{cxx}}$ and $E_0^{\mathrm{cxh}}$, respectively:
\begin{equation}
    \mathcal{P}^{(2)} = \mathcal{P}_{U_\mathrm{cxh}} \circ \mathcal{P}_{U_\mathrm{cxx}}.
\end{equation}

\subsubsection{Action of the parity checks}

For brevity, we denote the projectors in Eqs.~\eqref{eq:projectorZ} and~\eqref{eq:projectorX} by $\Pi_Z^{-}\equiv E_0^{\mathrm{cxx}}$ and $\Pi_X^{+}\equiv E_0^{\mathrm{cxh}}$; they project onto the subspace with $Z_{D_i}Z_{F_i}=-1$ and $X_{D_i}X_{F_i}=+1$ for all $i$, respectively.
To illustrate the action of the parity checks in the ideal setting, consider the noiseless input state $|G\rangle_D|G\rangle_F$. Conditional on successful post-selection in the first round, the action of $\Pi_Z^{-}$ yields the normalized state
\begin{equation}
\begin{split}
    &\frac{|0\rangle_D^{\otimes N}|1\rangle_F^{\otimes N}+|1\rangle_D^{\otimes N}|0\rangle_F^{\otimes N}}{\sqrt{2}}\\
    &\qquad=\frac{1}{\sqrt{2}}\Bigl(\bigotimes_{i=1}^{N}|01\rangle_{D_iF_i}+\bigotimes_{i=1}^{N}|10\rangle_{D_iF_i}\Bigr).
\end{split}
\end{equation}
The corresponding acceptance probability of the first round is therefore $1/2$. 
After the flags are read out, the data register remains in $|G\rangle$, which serves as the input to the second round. To analyze this round, let $|x_X\rangle=H^{\otimes N}|x\rangle$ denote the $X$-basis state labeled by the bit string $x\in\{0,1\}^N$. In this basis, $|G\rangle$ is a uniform superposition of all even-parity strings [Eq.~\eqref{eq:G+-Xbasis}]. The projector $\Pi_X^{+}$ selects equal strings in the two copies, so its action on $|G\rangle_D|G\rangle_F$ yields the normalized state $2^{-(N-1)/2}\sum_{x:\,|x|\,\mathrm{even}}|x_X\rangle_D|x_X\rangle_F$ with acceptance probability $2^{-(N-1)}$. Reading out the flags again leaves the data register in $|G\rangle$. The ideal GHZ state is thus a fixed point of the full cycle, $\mathcal{P}^{(2)}[\rho_{\mathrm{G}}]=\rho_{\mathrm{G}}$.

The ideal GHZ state satisfies all $N$ local parity constraints induced by the $Z$- and $X$-type checks. Local noise, however, generically violates these constraints. Consequently, the probability that a noisy state satisfies all $N$ local conditions by accident decays exponentially with $N$.

For a general noise model, the input to a single round of the protocol consists of two identical copies of the perturbed state defined in Eq.~\eqref{error}. To first order in the noise strength, the corresponding two-copy state can be expanded as
\begin{equation}
    \rho_{\mathrm{in}} \otimes \rho_{\mathrm{in}}
    = \rho_{\mathrm{G}} \otimes \rho_{\mathrm{G}}
    + \varepsilon\left(\rho_{\mathrm{G}} \otimes M + M \otimes \rho_{\mathrm{G}}\right)
    + \mathcal{O}(\varepsilon^2).
\end{equation}
In every term up to first order in $\varepsilon$, at least one of the two input copies is in the ideal state $\rho_{\mathrm{G^+}}$. Since the projector $\Pi_Z^{-}$ selects complementary computational-basis strings in the two copies, only the matrix elements of $M$ within the logical GHZ subspace $\mathcal{L}=\operatorname{span}\{|0^N\rangle,|1^N\rangle\}$ contribute to the first-order output. Consequently, all perturbations outside this subspace are suppressed to second order. In the following, we show that the second distillation round removes the first-order contribution of the remaining logical perturbation after normalization.

\paragraph{First round}
We now examine the output of the first round of the protocol for arbitrary noise $M$, using the $N$-site parity-check projector. Let the unnormalized accepted state on the data register be denoted by
\begin{equation}
    A(\varepsilon)=A_0+\varepsilon A_1+\mathcal{O}(\varepsilon^2),
\end{equation}
where
\begin{align}
    A_0&=K_Z(\rho_{\mathrm{G}} \otimes \rho_{\mathrm{G}})K_Z^{\dagger},
    \\
    A_1&=K_Z(\rho_{\mathrm{G}} \otimes M+M \otimes \rho_{\mathrm{G}})K_Z^{\dagger}.
\end{align}
The corresponding success probability admits the expansion
\begin{equation}
    p(\varepsilon)=p_0+\varepsilon p_1+\mathcal{O}(\varepsilon^2)
    =\mathrm{Tr}(A_0)+\varepsilon\,\mathrm{Tr}(A_1)+\mathcal{O}(\varepsilon^2).
\end{equation}
Accordingly, the normalized output state after the first $Z$-parity-check round is given by
\begin{equation}
    \rho_1=\frac{A(\varepsilon)}{p(\varepsilon)}=\rho_{\mathrm{G}}+\varepsilon\left(\frac{A_1}{p_0}-\frac{p_1}{p_0}\rho_{\mathrm{G}}\right)+\mathcal{O}(\varepsilon^2).
\end{equation}
The first-order contribution $A_1$ can be derived using the spectral representation of the odd $Z$-parity projector. For the $N$-qubit registers, one may write
\begin{align}
    \Pi_Z^{-}&=\sum_{x\in\{0,1\}^{N}} |x\rangle\langle x|_D \otimes |\bar{x}\rangle\langle \bar{x}|_F, \\
    K_Z(D \otimes F)K_Z^{\dagger}
    &=\sum_{x,y\in\{0,1\}^{N}} \langle \bar{x}|F|\bar{y}\rangle \, \langle x|D|y\rangle \, |x\rangle\langle y|.
\end{align}
Here, $D$ and $F$ are arbitrary operators acting on the data and flag registers, respectively, \(\bar x\) denotes the bitwise complement of the bit string \(x\), and $K_Z=\sum_{x}|x\rangle\langle x|_D\otimes\langle\bar{x}|_F$ is the Kraus operator of the accepted record $0^N$ of the CNOT-X round, with $\Pi_Z^{-}=K_Z^{\dagger}K_Z$.
After one round of the $Z$-parity-check protocol, the normalized state can be written as
\begin{equation}\label{eq:round1_output}
\begin{split}
    \mathcal{P}_Z\left[\rho_{\mathrm{G}}+\varepsilon M\right]
    &= \rho_{\mathrm{G}} \\
    &\quad + \varepsilon \, \alpha \, |0\rangle^{\otimes N}\langle 1|^{\otimes N} \\
    &\quad + \varepsilon \, \alpha^* \, |1\rangle^{\otimes N}\langle 0|^{\otimes N}
    + \mathcal{O}(\varepsilon^2).
\end{split}
\end{equation}
where the coefficient is given by $\alpha=-2\langle G^-|M|G^-\rangle$. For the sake of clarity, from here we introduce a new notation of
\begin{equation}
    \ket{G^{\pm}}=\frac{\ket{0^N}\pm\ket{1^N}}{\sqrt{2}}.
\end{equation}
Hence $|G\rangle\equiv|G^{+}\rangle$ and $\rho_{\mathrm{G}}\equiv\rho_{\mathrm{G^+}}$. A detailed derivation is provided in Appendix \ref{app:first_order}.

We note that, in particular, coherent errors populate $|G^-\rangle$ only at second order, so $\alpha=0$ and the first round alone already eliminates the entire first-order perturbation of the density matrix.

\paragraph{Second round}

After the first Z-parity step, all first-order noise contribution outside the GHZ code subspace is removed.
The remaining contribution is a logical phase error proportional to $\alpha$: it transfers population from $|G^+\rangle$ to $|G^-\rangle$, which appears in the density matrix as the term $\varepsilon\alpha X_L$. 
Accordingly, and since $\alpha$ is real, Eq.~\eqref{eq:round1_output} can be written with the logical operator $X_L=|0\rangle^{\otimes N}\langle 1|^{\otimes N}+|1\rangle^{\otimes N}\langle 0|^{\otimes N}$ as
\begin{equation}\label{eq:input2}
    \mathcal{P}_Z\left[\rho_{{\mathrm{G^+}}}+\varepsilon M\right]
    = \rho_{\mathrm{G^+}} + \varepsilon \alpha X_L + \mathcal{O}(\varepsilon^2),
\end{equation}
whereas, upon expressing the state in the $\{|G^+\rangle, |G^-\rangle\}$ basis and using the corresponding $X$-basis decomposition of $|G^\pm\rangle$, one obtains
\begin{equation}
    \mathcal{P}_Z\left[\rho_{{\mathrm{G^+}}}+\varepsilon M\right]
    = (1+\varepsilon \alpha)\rho_{\mathrm{G^+}} - \varepsilon \alpha \, \rho_{\mathrm{G^-}} + \mathcal{O}(\varepsilon^2).
\end{equation}

The spectral representation of the $X$-parity projector in Eq.~\eqref{eq:projectorX} is given by
\begin{align}
    \Pi_X^+
    &= \sum_{x\in\{0,1\}^N}
    |x_X\rangle\!\langle x_X|_D \otimes |x_X\rangle\!\langle x_X|_F, \\
    &K_X(D\otimes F)K_X^{\dagger} \nonumber\\
    &= \sum_{x,y\in\{0,1\}^N}
    \langle x_X|D|y_X\rangle\,
    \langle x_X|F|y_X\rangle\,
    |x_X\rangle\!\langle y_X|, \label{eq:projXspectral}
\end{align}
where $|x_X\rangle = H^{\otimes N}|x\rangle$ denotes the $X$-basis states, and $K_X=\sum_{x}|x_X\rangle\langle x_X|_D\otimes\langle x_X|_F$, with $\Pi_X^{+}=K_X^{\dagger}K_X$, is the Kraus operator of the accepted record $0^N$ of the CNOT-H round.

A key observation is that the states $|G^+\rangle$ and $|G^-\rangle$ admit decompositions in the $X$ basis as uniform superpositions over even- and odd-parity $X$ strings, respectively:
\begin{align}\label{eq:G+-Xbasis}
    |G^+\rangle &= \frac{1}{2^{(N-1)/2}} \sum_{x:\,|x|\,\mathrm{even}} |x_X\rangle, \\
    |G^-\rangle &= \frac{1}{2^{(N-1)/2}} \label{eq:G--Xbasis}\sum_{x:\,|x|\,\mathrm{odd}} |x_X\rangle.
\end{align}
It follows that, in the $X$ basis, $\rho_{\mathrm{G^+}}$ has nonvanishing matrix elements equal to $2^{-(N-1)}$ only for pairs of indices corresponding to even-parity bit strings. Likewise, $\rho_{\mathrm{G^-}}$ has nonvanishing matrix elements equal to $2^{-(N-1)}$ only for pairs of indices corresponding to odd-parity bit strings. 

The action of Eq.~\eqref{eq:projXspectral} on the two-copy input state in Eq.~\eqref{eq:input2} yields the unnormalized state
\begin{equation}
    A(\varepsilon)=\frac{1}{2^{N-1}}(1+2\varepsilon \alpha)\rho_{\mathrm{G^+}}+\mathcal{O}(\varepsilon^2),
\end{equation}
where we used the $X_L=\rho_{\mathrm{G^+}}-\rho_{\mathrm{G^-}}$. A detailed derivation is provided in Appendix~\ref{app:first_order}. After normalization, the output state following the $X$-parity-check round is given by
\begin{equation}
    \mathcal{P}_X\left[\mathcal{P}_Z\left[\rho_{\mathrm{G^+}}+\varepsilon M\right]\right]=\rho_{\mathrm{G^+}}+\mathcal{O}(\varepsilon^2).\label{eq:cycle_output}
\end{equation}
Thus, one complete round consisting of a $Z$-parity check followed by an $X$-parity check suppresses the noise to second order, leaving only $\mathcal{O}(\varepsilon^2)$ contributions. 

The input infidelity is $1-\mathcal{F}_{\mathrm{in}}=-\varepsilon\langle G^+|M|G^+\rangle+\mathcal{O}(\varepsilon^2)$. If it is linear in $\varepsilon$, i.e., $\langle G^+|M|G^+\rangle\neq0$, Eq.~\eqref{eq:cycle_output} implies a quadratic suppression of the infidelity, $1-\mathcal{F}_{\mathrm{out}}=\mathcal{O}\bigl((1-\mathcal{F}_{\mathrm{in}})^2\bigr)$. Otherwise, the input infidelity is itself $\mathcal{O}(\varepsilon^2)$, and a higher-order analysis is required to determine the improvement.

\subsection{White noise}
\label{sec:noise}

For a particular example, we consider white-noise-affected GHZ state,
\begin{equation}
    \rho_{\mathrm{in}}=w\rho_\mathrm{{G^+}} + (1-w)\frac{I}{d},
\end{equation}
where $w=1-\varepsilon$ denotes the initial GHZ weight, corresponding to the input fidelity $\mathcal{F}_{\mathrm{in}}=w+(1-w)/d$, $M=I/d-\rho_\mathrm{G^+}$ and $d=2^N$ is the dimension of the N-qubit Hilbert space. Therefore, $m_{00}=m_{11}=1/d-1/2$ and $m_{01}=m_{10}=-1/2$, which yields $\alpha=-2^{1-N}$.

Thus the perturbative first-round result for white noise near $w=1$ is
\begin{equation}\label{eq:whiteZ1out}
    \rho_\mathrm{1,Z} = \rho_{\mathrm{{G^+}}} - \varepsilon 2^{1-N} X_L + \mathcal{O}(\varepsilon^2),
\end{equation}

In the next step, we apply the second X-round to two identical states of $\rho_\mathrm{1,Z}$ from Eq.~\eqref{eq:whiteZ1out} in this perturbative regime.
This acts separately on the even and odd subspaces.  To first order, it yields the unnormalized
\begin{equation}
    \tilde{\rho}_\mathrm{2,X}= \frac{1}{2^{N-1}}\left(1-\frac{4\varepsilon}{2^N}\right) \rho_\mathrm{{G^+}} + \mathcal{O}(\varepsilon^2),
\end{equation}
which, after normalization, becomes the ideal GHZ state, and the white noise has been removed in first order and remains in second order only,
\begin{equation}
    \rho_\mathrm{2,X}=\rho_\mathrm{{G^+}}+\mathcal{O}(\varepsilon^2).
\end{equation}
The error correction scheme in the first $Z$-round converts the $\mathcal{O}(\varepsilon)$ white noise into an $\mathcal{O}(\varepsilon)$ population in the odd $X$-parity logical state $|G^-\rangle$, then the second $X$-round squares that population, resulting in $\mathcal{O}(\varepsilon^2)$. The complete $\varepsilon^2$ coefficient, which includes a larger contribution from bit-flip populations, is discussed in Appendix~\ref{app:first_order}. 

\begin{figure}[t]
    \centering
    \includegraphics[width=\columnwidth]{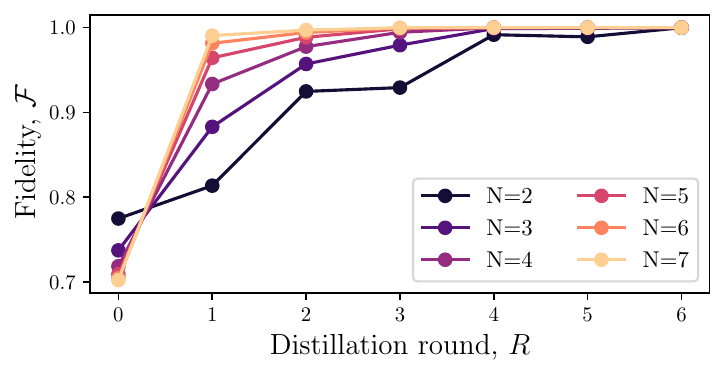}
    \caption{\label{fig:ghz-fidelity}GHZ state fidelity as a function of the distillation round for different system sizes; each round is one parity check, CXX (odd) or CXH (even), so two rounds form one cycle. 
    The initial states contain white noise with strength $\varepsilon=0.3$. The alternating parity-check protocol rapidly increases the fidelity, with larger GHZ states converging more quickly toward perfect fidelity.}
\end{figure}

For white noise, the output infidelity decreases exponentially with the number of qubits $N$,
\begin{equation}\label{eq:white-infidelity}
    1-\mathcal{F}_{1,Z}=2^{1-N}\varepsilon+\mathcal{O}(\varepsilon^2),
    \qquad
    1-\mathcal{F}_{2,X}=2^{1-N}\varepsilon^2+\mathcal{O}(\varepsilon^3),
\end{equation}
after the first round and after a complete cycle, respectively (Fig.~\ref{fig:ghz-fidelity}). This scaling originates from the $N$ local odd $Z$-parity checks of the first round, whose success probability is
\begin{equation}
    p_Z=\frac{w^2}{2}+\frac{1-w^2}{2^N}.
\end{equation}
The ideal GHZ component passes all checks coherently with probability $1/2$, whereas a pair containing at least one maximally mixed copy must pass $N$ independent checks, each with probability $1/2$, giving the $2^{-N}$ factor.
This advantage is specific to errors that leave the logical subspace. The logical phase error that survives the first round, $\alpha=-2\langle G^-|M|G^-\rangle$, equals $-2^{1-N}$ for white noise, whereas for independent single-qubit dephasing or depolarizing noise every single $Z$ error maps $|G^+\rangle$ to $|G^-\rangle$, so that $|\alpha|$ grows linearly with $N$ and the tolerable error rate per qubit decreases with $N$.

A distillation threshold is defined as the minimum input-state fidelity required for repeated two-round alternating parity-check cycles to converge asymptotically to the ideal GHZ state. Below this threshold, the state cannot be distilled using the present protocol.
This threshold cannot be read off from the one-cycle map. The protocol keeps the state diagonal in the GHZ basis, but after one cycle it is no longer of the white-noise form, so the crossing $\mathcal{F}_{\mathrm{out}}=\mathcal{F}_{\mathrm{in}}\equiv\mathcal{F}_1$ is not a fixed point of the iterated protocol. We therefore iterate the exact map until convergence; for white-noise inputs, it reduces, for any $N$, to four populations: those of $\ket{G^\pm}$ and one common value each for the remaining even- and odd-$X$-parity GHZ-basis states. For all sizes studied ($N\leq24$), every orbit converges to one of three attracting fixed points: the target $\rho_{\mathrm{G^+}}$, the maximally mixed state $\rho_{\mathrm{M}}=I/d$, or the separable classical mixture $\rho_{\mathrm{C}}=(\ket{0^N}\bra{0^N}+\ket{1^N}\bra{1^N})/2=(\rho_{\mathrm{G^+}}+\rho_{\mathrm{G^-}})/2$ of fidelity $1/2$.

\begin{figure}[!t]
    \centering
    \textbf{(a)}\par
    \includegraphics[width=\columnwidth]{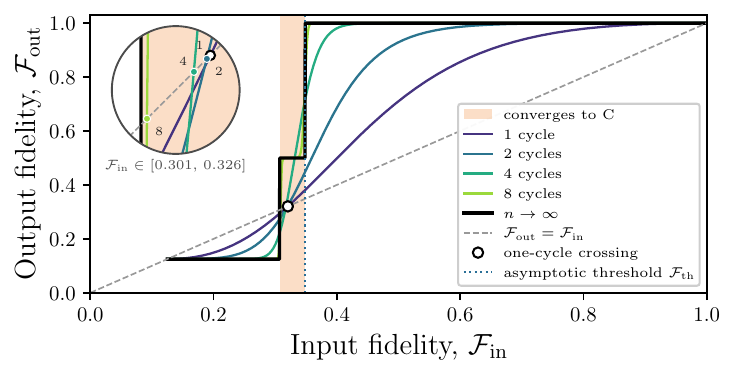}\par
    \vspace{1ex}
    \textbf{(b)}\par
    \includegraphics[width=\columnwidth]{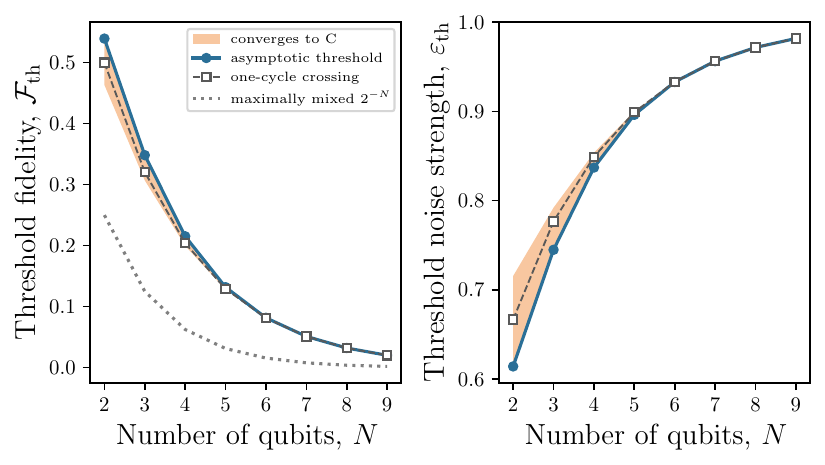}\par
    \vspace{1ex}
    \textbf{(c)}\par
    \includegraphics[width=\columnwidth]{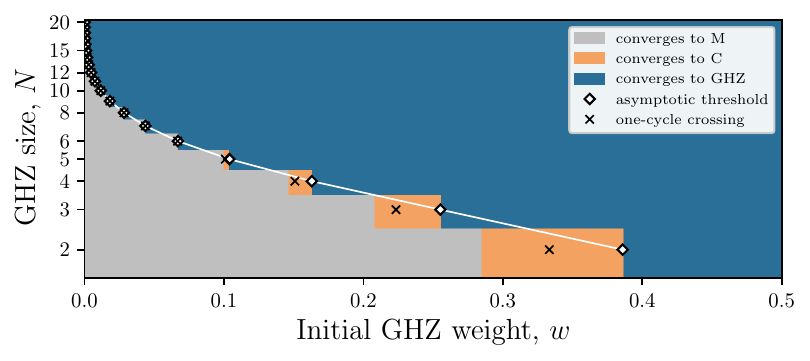}
    \caption{Threshold behavior of the alternating GHZ-state distillation protocol. (a) Output fidelity $\mathcal{F}_{\mathrm{out}}$ after $n$ two-round cycles as a function of the input fidelity $\mathcal{F}_{\mathrm{in}}$ for $N=3$; the inset magnifies the threshold region, with the crossings of the $n$-cycle curves labeled by $n$. The one-cycle curve crosses the line $\mathcal{F}_{\mathrm{out}}=\mathcal{F}_{\mathrm{in}}$ at $\mathcal{F}_1$ (circle), inside the interval converging to $\rho_{\mathrm{C}}$ (shaded), whereas the $n\to\infty$ map reaches unit fidelity only above the asymptotic threshold $\mathcal{F}_{\mathrm{th}}$ (dotted line). (b) Threshold fidelity $\mathcal{F}_{\mathrm{th}}$ and the corresponding white-noise threshold $\varepsilon_{\mathrm{th}}=1-w_{\mathrm{th}}$ as functions of the number of qubits $N$, compared with the one-cycle crossing; the band marks the inputs converging to $\rho_{\mathrm{C}}$. As $N$ increases, the threshold fidelity decreases, and the protocol tolerates a larger white-noise contribution. (c) End state of the iterated protocol as a function of the initial GHZ weight $w$ and the number of qubits $N$; M, C and GHZ denote $\rho_{\mathrm{M}}$, $\rho_{\mathrm{C}}$ and $\rho_{\mathrm{G^+}}$.}
    \label{fig:ghz-fidelity-thresholds}
\end{figure}

With increasing $w$, the end state changes from $\rho_{\mathrm{M}}$ to $\rho_{\mathrm{C}}$ at $w_{\mathrm{C}}$ and from $\rho_{\mathrm{C}}$ to $\rho_{\mathrm{G^+}}$ at $w_{\mathrm{th}}$, which defines the asymptotic threshold $\mathcal{F}_{\mathrm{th}}=w_{\mathrm{th}}+(1-w_{\mathrm{th}})/d$ and $\varepsilon_{\mathrm{th}}=1-w_{\mathrm{th}}$ [Fig.~\ref{fig:ghz-fidelity-thresholds}(c)]. For $w_{\mathrm{C}}<w<w_{\mathrm{th}}$, the weight outside the logical subspace is removed while the $\ket{G^-}$ population grows to $1/2$, so a transient fidelity gain does not imply distillation: for $N=3$ and $w=0.24$, the fidelity rises from $0.335$ to $0.596$ in five cycles and then relaxes to $1/2$. This window shrinks rapidly with $N$: $(w_{\mathrm{th}}-w_{\mathrm{C}})/w_{\mathrm{th}}$ falls from $0.26$ at $N=2$ to $7\times10^{-3}$ at $N=6$ and $2\times10^{-8}$ at $N=8$, and for $N\geq9$ no window is resolved (relative precision $10^{-13}$ in $w$), the end state changing directly from $\rho_{\mathrm{M}}$ to $\rho_{\mathrm{G^+}}$. For $N\leq6$, the one-cycle crossing lies inside the window and underestimates the threshold [$\mathcal{F}_1=0.320$ versus $\mathcal{F}_{\mathrm{th}}=0.348$ for $N=3$, Fig.~\ref{fig:ghz-fidelity-thresholds}(a)]; for $N\geq7$ it lies slightly above $\mathcal{F}_{\mathrm{th}}$, with a relative deviation below $10^{-3}$ that vanishes rapidly with $N$.
The threshold fidelity decreases as the number of qubits $N$ in the GHZ state increases. The threshold fidelities and the corresponding critical white-noise strengths are shown in Fig.~\ref{fig:ghz-fidelity-thresholds}.

\subsection{Extended protocol}
\label{sec:ext}

In this section, we incorporate additional acceptable branches in the selective measurement step in order to increase the success probability of the protocol. With these acceptance sets, the two rounds coincide with the subprotocols P1 and P2 of Ref.~\cite{MPPVK98}, applied in reverse order. 
We derive and show that in the first-order perturbative picture, the strict protocol studied so far, which accepts only the all-zero outcome, and the extended protocol yield identical output states after a complete two-round cycle. However, as the length of the GHZ state increases, the extended protocol achieves an exponentially higher success rate.
The difference between the two protocols emerges at second order, as derived in Appendix~\ref{app:all-branch}. For certain non-GHZ-diagonal inputs, the strict protocol may outperform the extended protocol by requiring fewer distillation rounds, thereby consuming fewer resource copies.
For GHZ-diagonal inputs, e.g., white noise, the two protocols yield the same exact output states.

\subsubsection{First-order output for all correctable measurement branches}
First, let us introduce which measurement branches the protocol accepts.
The protocol accepts the following outcome sets
\begin{equation}
    C_Z=\{0^N,1^N\},
    \qquad
    C_X=\{m:|m|\ \text{is even}\},
\end{equation}
where $|m|$ denotes the Hamming weight of the strings. The accepted outcomes are merged: the specific outcome $m\in C_Z$ or $m\in C_X$ is used only to decide on acceptance and is then discarded, so the output state is the normalized sum of the corresponding conditional states, and no information about $m$ is used in the subsequent rounds.

In the following, we derive the output state after the first Z- and second X-parity check for an arbitrary noisy input GHZ state.
The two-copy input expands as
\begin{equation}
    \rho_{\mathrm{in}}\otimes\rho_{\mathrm{in}}
    =
    \rho_\mathrm{{G^+}}\otimes \rho_\mathrm{{G^+}}
    +\varepsilon(\rho_\mathrm{{G^+}}\otimes M+M\otimes \rho_\mathrm{{G^+}})
    +\mathcal{O}(\varepsilon^2).
\end{equation}
The unnormalized conditional states after the Z and X checks satisfy, respectively
\begin{align}
    \langle x|A_Z^{(m)}|y\rangle
    &=
    D_{xy}\,
    F_{\bar{x}\oplus m,\bar{y}\oplus m},
    \label{eq:allbranches-z-map}\\
    \langle x_X|A_X^{(m)}|y_X\rangle
    &=
    (D_X)_{xy}\,
    (F_X)_{x\oplus m,y\oplus m},
    \label{eq:allbranches-x-map}
\end{align} 
where $D_{xy}=\langle x|D|y\rangle$ and $(D_X)_{xy}=\langle x_X|D|y_X\rangle$ are the matrix elements of the data operator in the $Z$ and $X$ bases, and similarly for the flag operator $F$.

\paragraph{First round: accepting $0^N$ and $1^N$}

For each accepted record, write
\begin{equation}
    A_Z^{(m)}
    =
    A_{Z,0}^{(m)}
    +\varepsilon A_{Z,1}^{(m)}
    +\mathcal{O}(\varepsilon^2).
\end{equation}
On the ideal input, both accepted branches give
\begin{equation}
    A_{Z,0}^{(0^N)}
    =
    A_{Z,0}^{(1^N)}
    =
    \frac{1}{2}\rho_\mathrm{{G^+}}.
\end{equation}

Expanding Eq.~\eqref{eq:allbranches-z-map} to the first-order term,
\begin{equation}
    \langle x|A_{Z,1}^{(m)}|y\rangle
    =
    (\rho_\mathrm{{G^+}})_{xy}M_{\bar{x}\oplus m,\bar{y}\oplus m}
    +
    M_{xy}(\rho_\mathrm{{G^+}})_{\bar{x}\oplus m,\bar{y}\oplus m}.
\end{equation}
For both accepted outcomes $m\in\{0^N,1^N\}$, the first-order contribution $A_{Z,1}^{(m)}$ is entirely supported within the logical GHZ subspace $\mathcal L=\operatorname{span}\{|0^N\rangle,|1^N\rangle\}$. Consequently, the first round eliminates all first-order contributions outside this subspace.

After normalization, in first order, the output state of the first round is
\begin{equation}\label{eq:allbranches-rho1}
\rho_1
=
\rho_\mathrm{{G^+}}+\varepsilon\left(\alpha X_L+\beta Z_L\mathbin{-}\gamma Y_L\right)
+\mathcal{O}(\varepsilon^2),
\end{equation}
where $X_L,Z_L,Y_L$ are logical operators, and the coefficients are given in Appendix~\ref{app:all-branch}. 
Note that, in contrast to the strict protocol (accepting only $m=0^N$), which had only a logical $X_L$ contribution, additional logical errors arise here.

\paragraph{Second round: accepting all even-parity outcomes}

Expressing Eq.~\eqref{eq:allbranches-rho1} first in the GHZ basis ${|G^+\rangle,|G^-\rangle}$
\begin{equation}
\begin{aligned}
\rho_1 ={}&
(1+\varepsilon\alpha)\rho_\mathrm{{G^+}}
-\varepsilon\alpha\,\rho_\mathrm{{G^-}} \\
&+\varepsilon(\beta-i\gamma)|\mathrm{{G^+}}\rangle\langle \mathrm{{G^-}}| \\
&+\varepsilon(\beta+i\gamma)|\mathrm{{G^-}}\rangle\langle \mathrm{{G^+}}|
+\mathcal{O}(\varepsilon^2).
\end{aligned}
\end{equation}
Using the $X$-basis expansions in Eqs.~\eqref{eq:G+-Xbasis}
and~\eqref{eq:G--Xbasis}, only the even-even block of
$(\rho_1)_X$ retains the ideal GHZ contribution along with its first-order correction, while the remaining blocks contain only
perturbative contributions.
Consequently, the $X$-round produces a linear contribution only to the even-even subspace
\begin{equation}
A_X^{C_X}(\rho_1)
= (1+2\varepsilon\alpha)\,\rho_\mathrm{{G^+}}
+\mathcal{O}(\varepsilon^2),
\end{equation}
while the other blocks contribute at $\mathcal{O}(\varepsilon^2)$. Hence, after normalization, the output state after two complete $Z$ and $X$ rounds
\begin{equation}
\mathcal{P}_X^{C_X}\!\left(
\mathcal{P}_Z^{C_Z}(\rho_\mathrm{{G^+}}+\varepsilon M)
\right)
=
\rho_\mathrm{{G^+}}+\mathcal{O}(\varepsilon^2).
\end{equation}


We note that both protocols eliminate first-order errors over a complete two-round cycle. For general inputs, their output states can differ at order $\mathcal{O}(\varepsilon^2)$, whereas for GHZ-diagonal inputs the normalized outputs coincide exactly. The difference originates from the imbalance and the imaginary coherence between complementary bit strings $x$ and $\bar{x}$, which the strict rule removes but the extended rule retains. Within the logical subspace, these are the $\beta Z_L$ and $\gamma Y_L$ terms in Eq.~\eqref{eq:allbranches-rho1}, which add a coherence between $|G^+\rangle$ and $|G^-\rangle$ to the cycle output at $\mathcal{O}(\varepsilon^2)$. The fidelities differ at this order only through the analogous terms outside the logical subspace [Eq.~\eqref{appeq:fidelity-difference}]. An explicit example is provided by the amplitude-imbalanced inputs discussed below: the strict rule returns the exact GHZ state after one round, whereas the extended rule does not [Fig.~\ref{fig:resource-fidelity}].
The exact equality for GHZ-diagonal inputs follows from a symmetry argument. A state is GHZ-diagonal if and only if it commutes with the GHZ stabilizer group, generated by $X^{\otimes N}$ and $Z_iZ_j$. By Eq.~\eqref{eq:allbranches-z-map}, the $1^N$ branch equals the $0^N$ branch with the flag copy replaced by $X^{\otimes N}FX^{\otimes N}$, and by Eq.~\eqref{eq:allbranches-x-map} each even-weight branch $m$ equals the $0^N$ branch with the flag copy replaced by $Z^mFZ^m$, where $Z^m$ is a product of $Z_iZ_j$. For GHZ-diagonal inputs, all accepted branches therefore give the same unnormalized operator, which proves the equality of the outputs and the factors in Eq.~\eqref{eq:ghzdiag-factors}. Since the entrywise products in Eqs.~\eqref{eq:allbranches-z-map} and~\eqref{eq:allbranches-x-map} preserve this symmetry, the output is again GHZ-diagonal, and the argument applies to every round.

\subsubsection{Success rate and raw-copy consumption}

For a general input $\rho_{\mathrm{in}}=\rho_\mathrm{{G^+}}+\varepsilon M$, define
\begin{equation}
t=\langle 0^N|M|0^N\rangle
+\langle 1^N|M|1^N\rangle,
\qquad
\alpha=-2\langle G^-|M|G^-\rangle.
\end{equation}
The first-round success probabilities are
\begin{align}
p_Z^{\mathrm{str}}
&=\frac12+\varepsilon t+\mathcal{O}(\varepsilon^2),\\
p_Z^{\mathrm{ext}}
&=1+2\varepsilon t+\mathcal{O}(\varepsilon^2).
\end{align}
The respective second-round success probabilities are
\begin{align}
p_X^{\mathrm{str}}
&=2^{-(N-1)}(1+2\varepsilon\alpha)+\mathcal{O}(\varepsilon^2),\\
p_X^{\mathrm{ext}}
&=1+2\varepsilon\alpha+\mathcal{O}(\varepsilon^2).
\end{align}

For GHZ-diagonal inputs
\begin{equation}\label{eq:ghzdiag-factors}
p_Z^{\mathrm{ext}}=2p_Z^{\mathrm{str}},
\qquad
p_X^{\mathrm{ext}}=2^{N-1}p_X^{\mathrm{str}}.
\end{equation}
In particular, for ideal GHZ inputs
\begin{equation}
p_Z^{\mathrm{str}}=\frac12,
\qquad
p_X^{\mathrm{str}}=2^{-(N-1)},
\qquad
p_Z^{\mathrm{ext}}=p_X^{\mathrm{ext}}=1.
\end{equation}

Each attempt consumes $2^R$ raw states to prepare a final output after $R$ rounds. If any branch fails, (in the absence of memory) the entire tree is discarded. However, quantum memories allow the successful intermediate states to be retained, so that only failed branches need to be reproduced, reducing the resource cost.
The expected raw-copy resource cost is
\begin{equation}\label{eq:raw-cost}
C_{\mathrm{r}}
= \prod_{i=1}^{R} \frac{2}{p_i}
= \frac{2^{R}}{\displaystyle\prod_{i=1}^{R} p_i}.
\end{equation}
The resource formula applies separately to each protocol,
using its actual round-dependent success probabilities.
The perturbative expressions above approximate these
probabilities near the ideal GHZ state.

For GHZ-diagonal inputs, the two rules give identical states after every round, so by Eq.~\eqref{eq:ghzdiag-factors} each cycle of the extended protocol succeeds $2^N$ times more often. Equation~\eqref{eq:raw-cost} then gives $C_{\mathrm{r}}^{\mathrm{str}}/C_{\mathrm{r}}^{\mathrm{ext}}=2^{kN}$ after $k$ cycles; near the ideal state, one cycle costs $2^{N+2}$ raw copies under the strict rule and $4$ under the extended one. The extended protocol is therefore the appropriate choice for GHZ-diagonal noise, including white noise, and the strict rule can be advantageous only for non-GHZ-diagonal inputs.

\begin{figure}[t]
    \centering
    \includegraphics[width=\columnwidth]{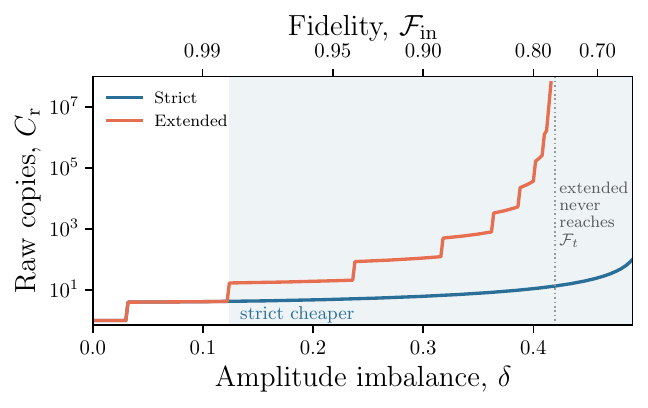}
    \caption{Expected raw-copy cost with memory, $C_{\mathrm{r}}$, to reach $\mathcal{F}_t=0.999$ for amplitude-imbalanced inputs $|G_\delta\rangle$ under the strict and extended protocols, each stopped after the first round reaching $\mathcal{F}_t$; inputs with $\mathcal{F}_{\mathrm{in}}\geq\mathcal{F}_t$ cost one copy. The top axis gives the input fidelity. In the shaded region, the strict protocol is cheaper; to the right of the dotted line, the extended protocol never reaches $\mathcal{F}_t$. The costs do not depend on $N$.}
    \label{fig:resource-fidelity}
\end{figure}

We numerically compare the raw-copy consumption
of the strict and extended protocols for non-GHZ-diagonal inputs, particularly amplitude-imbalanced GHZ-like states,
$|G_\delta\rangle=\sqrt{1/2+\delta}\,|0^N\rangle
+\sqrt{1/2-\delta}\,|1^N\rangle$,
with $0<|\delta|<1/2$ and input fidelity $\mathcal{F}_{\mathrm{in}}=(1+\sqrt{1-4\delta^2})/2$. Each protocol is stopped after the first round whose output reaches the target fidelity $\mathcal{F}_t=0.999$, and the cost is evaluated with memory.
A single strict CXX round returns the exact GHZ state with probability $p_Z^{\mathrm{str}}=1/2-2\delta^2$, so the strict protocol stops after one round at a cost $C_{\mathrm{r}}=4/(1-4\delta^2)$. The extended first round accepts with unit probability but lowers the fidelity to $1-2\delta^2$, so the target is reached only after an even number of rounds. For $\delta\leq0.124$ ($\mathcal{F}_{\mathrm{in}}\geq0.984$), two rounds suffice and the extended protocol is marginally cheaper, by at most $0.2\%$ (Fig.~\ref{fig:resource-fidelity}). For larger imbalance, it requires at least four rounds and the strict protocol becomes cheaper, by orders of magnitude at large $\delta$; for $\delta>0.4196$ ($\mathcal{F}_{\mathrm{in}}<0.772$), the extended protocol converges to $\rho_{\mathrm{C}}$ and never reaches $\mathcal{F}_t$. Both costs are independent of $N$. Consequently, despite its smaller success probability, strict postselection consumes fewer raw copies for all but nearly ideal inputs.

\section{Discussion}
\label{sec:concl}

In this work, we have analyzed a two-step distillation protocol
for $N$-qubit GHZ states based on alternating CNOT-X and CNOT-H
subprotocols. The corresponding conditional operations implement
complementary parity checks associated with the two types of GHZ
stabilizer generators. The first round eliminates first-order
perturbations outside the logical GHZ subspace, while the second
suppresses the remaining logical perturbation. Consequently, a
complete distillation cycle reduces arbitrary weak perturbations
from $\mathcal{O}(\varepsilon)$ to $\mathcal{O}(\varepsilon^2)$.

For global white noise, we find that the output infidelity after a complete cycle scales as $1-\mathcal{F}_{\mathrm{out}}=2^{1-N}\varepsilon^2+\mathcal{O}(\varepsilon^3)$, demonstrating both quadratic noise suppression and an exponential improvement with system size. Furthermore, the asymptotic distillation threshold decreases with increasing $N$. Below this threshold, the iterated protocol converges either to the maximally mixed state or to a separable classical mixture, with the latter convergence regime narrowing rapidly as $N$ increases. This favorable scaling does not extend to independent local noise, whose single-qubit phase errors act within the logical subspace and accumulate linearly with $N$.

For GHZ-diagonal inputs, accepting all stabilizer-compatible measurement outcomes increases the success probabilities of the two rounds by factors of $2$ and $2^{N-1}$, respectively, while preserving the normalized outputs. Assuming ideal quantum memories, this reduces the expected raw-copy consumption by a factor of $2^{kN}$ after $k$ complete cycles. For the family of amplitude-imbalanced GHZ states, however, single-outcome postselection produces the exact GHZ state after a single round and, except for nearly ideal inputs, requires fewer input copies than the extended protocol, by orders of magnitude at large imbalance.

\backmatter

\section*{Data availability}
No datasets were generated or analyzed during the current study.

\section*{Code availability}
The source code used to generate the numerical results and figures presented in this work is publicly available in the associated GitHub repository~\cite{Rozgonyi-GitHub}.

\section*{Acknowledgements}
This research was supported
by the Ministry of Culture and Innovation, and the National Research, Development and Innovation Office within the Quantum Information National Laboratory of Hungary (Grant No.~2022-2.1.1-NL-2022-00004), the KDP-2021 scheme (Grant No.~C1790232), by the J\'{a}nos Bolyai Research Scholarship of the Hungarian Academy of Science and by
the NKFIH through the OTKA Grants K~134437. T.K.\ and O.K.\ were supported by the NKFIH (TKP-2021-NVA-04). T.K.\ is grateful for the support from the ``Frontline'' Research Excellence Programme of the NKFIH (Grant No.~KKP133827). O.K. was supported by the European Union's Horizon Europe research and innovation program under grant agreement No 101135699 via the project SPINUS.
\'A.R.\ thanks the support from CeFEMA -- Centre of Physics and Engineering of Advanced Materials, through contracts UID/04540/2025, UID/PRR/04540/2025, and UID/PRR2/04540/2025 with the Portuguese Ag\^{e}ncia para a Investiga\c{c}\~{a}o e Inova\c{c}\~{a}o AI2, and from LaPMET -- Laboratory of Physics for Materials and Emerging Technologies, through contract LA/P/0095/2020 with the Portuguese Ag\^{e}ncia para a Investiga\c{c}\~{a}o e Inova\c{c}\~{a}o AI2.


\section*{Competing interests}
The authors declare no competing interests.

\clearpage
\onecolumn
\begin{appendices}
\makeatletter\@addtoreset{equation}{section}\makeatother 

\section{Derivation of the check operators} \label{app:checkop}

In this appendix, we derive the check operators associated with the CNOT-X and CNOT-H subprotocols.
Consider a generic distillation step in which each party applies a two-qubit local unitary operator $U$ to the data and flag qubits, followed by a projective measurement of the flag qubit in the $Z$ basis. The protocol is declared successful only when the measurement outcome is $0$. The corresponding success probability is then given by
\begin{equation}
    p=\mathrm{Tr}\left(P_0 U\rho_{\mathrm{in}}U^\dagger\right)=\mathrm{Tr}\left(U^\dagger P_0 U\rho_{\mathrm{in}}\right)=\mathrm{Tr}\left(E_0\rho_{\mathrm{in}}\right),
\end{equation}
where
\begin{equation}
    P_0 = I_D \otimes |0\rangle\langle 0|_F = \frac{1}{2}\left(I_D+Z_F\right)
\end{equation}
projects onto the accepted flag subspace. Accordingly, the associated POVM element can be written as
\begin{equation}
    E_0 = U^\dagger\left(I_D \otimes |0\rangle\langle 0|_F\right)U = \frac{1}{2}\left(\hat{I}+\hat{O}\right),
\end{equation}
where the check operator is defined by
\begin{equation}
    \hat{O}=U^\dagger\left(I_D \otimes Z_F\right)U.
\end{equation}
For the CNOT-X unitary
\begin{equation}
    U_{\mathrm{cxx}}=(I_D \otimes X_F)\,\mathrm{CNOT}_{D\rightarrow F},
\end{equation}
the corresponding first-round check operator becomes
\begin{align}
    \hat{O}_{\mathrm{cxx}}
    &= U_{\mathrm{cxx}}^\dagger\left(I_D \otimes Z_F\right)U_{\mathrm{cxx}} \\
    &= \mathrm{CNOT}_{D\rightarrow F}\left(I_D \otimes (-Z_F)\right)\mathrm{CNOT}_{D\rightarrow F} \\
    &= -Z_D Z_F.
\end{align}
Here we have used the identity $X_F Z_F X_F=-Z_F$ together with the standard conjugation rule of the CNOT gate.

Similarly, for the CNOT-H unitary
\begin{equation}
    U_{\mathrm{cxh}}=(I_D \otimes H_F)\,\mathrm{CNOT}_{F\rightarrow D},
\end{equation}
the second-round check operator is obtained as
\begin{align}
    \hat{O}_{\mathrm{cxh}}
    &= U_{\mathrm{cxh}}^\dagger\left(I_D \otimes Z_F\right)U_{\mathrm{cxh}} \\
    &= \mathrm{CNOT}_{F\rightarrow D}\left(I_D \otimes H_F\right)\left(I_D \otimes Z_F\right)\left(I_D \otimes H_F\right)\mathrm{CNOT}_{F\rightarrow D} \\
    &= \mathrm{CNOT}_{F\rightarrow D}\left(I_D \otimes X_F\right)\mathrm{CNOT}_{F\rightarrow D} \\
    &= X_D X_F.
\end{align}
Here we have used the identity $H_F Z_F H_F=X_F$ together with the standard conjugation rule of the CNOT gate.

\section{Perturbative derivation of the output state} \label{app:first_order}
In this appendix, we derive the output state of the protocol after the first round of the $Z$-parity check and after the second round of the $X$-parity check, respectively.

\subsection{First $Z$-check round}
We consider two identical input copies of the perturbed state
\begin{equation}
    \rho_{\mathrm{in}}=\rho_{\mathrm{G}}+\varepsilon M.
\end{equation}
The corresponding two-copy state is
\begin{equation}
    \rho_{\mathrm{in}} \otimes \rho_{\mathrm{in}}
    = \rho_{\mathrm{G}} \otimes \rho_{\mathrm{G}}
    + \varepsilon\left(\rho_{\mathrm{G}} \otimes M + M \otimes \rho_{\mathrm{G}}\right)
    {}+ \varepsilon^2 M\otimes M.
\end{equation}
Let the unnormalized accepted state on the data register be denoted by
\begin{equation}
    A(\varepsilon)=A_0+\varepsilon A_1{}+\varepsilon^2A_2,
\end{equation}
with
\begin{align}
    A_0&=K_Z(\rho_{\mathrm{G}} \otimes \rho_{\mathrm{G}})K_Z^{\dagger}, \\
    A_1&=K_Z(\rho_{\mathrm{G}} \otimes M+M \otimes \rho_{\mathrm{G}})K_Z^{\dagger}, \\
    A_2&{}=K_Z(M\otimes M)K_Z^{\dagger}.
\end{align}
The success probability is $p(\varepsilon)=p_0+\varepsilon p_1+\varepsilon^2p_2$ with $p_i=\mathrm{Tr}(A_i)$.
The corresponding normalized output state is therefore
\begin{equation}
    \rho_1=\frac{A(\varepsilon)}{p(\varepsilon)}
    =\rho_{\mathrm{G}}+\varepsilon\left(\frac{A_1}{p_0}-\frac{p_1}{p_0}\rho_{\mathrm{G}}\right)
    {}+\varepsilon^2\left[\frac{A_2}{p_0}-\frac{p_1}{p_0^2}A_1+\left(\frac{p_1^2}{p_0^2}-\frac{p_2}{p_0}\right)\rho_{\mathrm{G}}\right]+\mathcal{O}(\varepsilon^3).
\end{equation}
Using the spectral representation of the odd $Z$-parity projector $\Pi_Z^{-}$ and the Kraus operator $K_Z$, both the zeroth-order term $A_0$ and the first-order correction $A_1$ can be evaluated explicitly. For the ideal contribution, one obtains
\begin{equation}
    A_0=\sum_{x,y}\langle \bar{x}|\rho_{\mathrm{G}}|\bar{y}\rangle \, \langle x|\rho_{\mathrm{G}}|y\rangle \, |x\rangle\langle y|
    = \begin{pmatrix}
        \frac{1}{4} & \frac{1}{4} \\
        \frac{1}{4} & \frac{1}{4}
      \end{pmatrix},
\end{equation}
where the matrix representation is written in the logical basis $\{|0\rangle^{\otimes N}, |1\rangle^{\otimes N}\}$. After normalization, one finds $A_0/p_0=\rho_{\mathrm{G}}$, showing that the zeroth-order output coincides with the logical GHZ state.

The first-order contribution can be written as
\begin{equation}
    A_1=\sum_{x,y}\left(\langle \bar{x}|M|\bar{y}\rangle\,\langle x|\rho_{\mathrm{G}}|y\rangle
    + \langle \bar{x}|\rho_{\mathrm{G}}|\bar{y}\rangle\,\langle x|M|y\rangle\right)|x\rangle\langle y|.
\end{equation}
Its matrix elements in the logical basis are then given by
\begin{align}
    A_1^{00}&=\left(\langle 0|M|0\rangle\langle 1|\rho_{\mathrm{G}}|1\rangle
    +\langle 0|\rho_{\mathrm{G}}|0\rangle\langle 1|M|1\rangle\right)|0\rangle\langle 0|
    =\frac{1}{2}(m_{00}+m_{11})|0\rangle\langle 0|, \\
    A_1^{11}&=\left(\langle 1|M|1\rangle\langle 0|\rho_{\mathrm{G}}|0\rangle
    +\langle 1|\rho_{\mathrm{G}}|1\rangle\langle 0|M|0\rangle\right)|1\rangle\langle 1|
    =\frac{1}{2}(m_{00}+m_{11})|1\rangle\langle 1|, \\
    A_1^{01}&=(A_1^{10})^*
    =\left(\langle 1|M|0\rangle\langle 0|\rho_{\mathrm{G}}|1\rangle
    +\langle 1|\rho_{\mathrm{G}}|0\rangle\langle 0|M|1\rangle\right)|0\rangle\langle 1|
    =\frac{1}{2}(m_{01}+m_{10})|0\rangle\langle 1|.
\end{align}
Here we have introduced the matrix elements $m_{00}=\langle 0|M|0\rangle$,
$m_{11}=\langle 1|M|1\rangle$, and $m_{01(10)}=\langle 0(1)|M|1(0)\rangle$.
The corresponding first-order contribution to the success probability is
\begin{equation}
    p_1=\mathrm{Tr}(A_1)=m_{00}+m_{11}.
\end{equation}
It is convenient to introduce the first-order correction
\begin{equation}
    \delta \rho_{\varepsilon}=\frac{A_1}{p_0}-\frac{p_1}{p_0}\rho_{\mathrm{G}}.
\end{equation}
Upon substituting the matrix elements and success probabilities obtained above, one finds that $\delta \rho_{\varepsilon}$ is traceless and has nonvanishing elements only in the off-diagonal block. More explicitly,
\begin{equation}
    \delta \rho_{\varepsilon} =
    \begin{pmatrix}
        0 & \alpha \\
        \alpha^* & 0
    \end{pmatrix},
\end{equation}
where the off-diagonal coefficient is given by
\begin{equation}
    \alpha=m_{01}+m_{10}-m_{00}-m_{11}=-2\langle G^-|M|G^-\rangle.
\end{equation}
The second-order contribution is
\begin{equation}
    A_2=\sum_{x,y}M_{xy}M_{\bar{x}\bar{y}}\,|x\rangle\langle y|,
    \qquad M_{xy}=\langle x|M|y\rangle,
\end{equation}
which, unlike $A_1$, also has elements outside the logical subspace. With $p_0=1/2$ and $A_1=p_1\rho_{\mathrm{G}}+\frac{1}{2}\alpha X_L$, where $X_L$ is the logical operator in Eq.~\eqref{eq:input2}, the coefficient of $\varepsilon^2$ in $\rho_1$ becomes
\begin{equation}\label{app:Q}
    Q=2A_2-2p_2\,\rho_{\mathrm{G}}-2p_1\alpha X_L.
\end{equation}%
Accordingly, after the first round of the $Z$-parity check, the output state takes the form
\begin{align}\label{app:round1_final_state}
    \mathcal{P}_Z\left[\rho_{\mathrm{G}}+\varepsilon M\right]
    &= \rho_{\mathrm{G}} \\
    &\quad + \varepsilon \, \alpha \, |0\rangle^{\otimes N}\langle 1|^{\otimes N} \\
    &\quad + \varepsilon \, \alpha^* \, |1\rangle^{\otimes N}\langle 0|^{\otimes N}
    {}+ \varepsilon^2Q+\mathcal{O}(\varepsilon^3).
\end{align}

\subsection{Second $X$-check round}

To analyze the second round, we express the first-round output in Eq.~\eqref{app:round1_final_state} in the logical GHZ basis $\{|G^+\rangle,|G^-\rangle\}$, where
\begin{equation}
    \ket{G^{\pm}}=\frac{\ket{0^N}\pm\ket{1^N}}{\sqrt{2}}.
\end{equation}
Defining $\rho_{G^\pm}=\ket{G^\pm}\bra{G^\pm}$, the logical $X_L$ operator can be written as
\begin{equation}
    X_L=\ket{0^N}\bra{1^N}+\ket{1^N}\bra{0^N}
    =\rho_{G^+}-\rho_{G^-}.
\end{equation}
Consequently, the state entering the second round is
\begin{equation}\label{app:input_round2}
    \rho_{1}=(1+\varepsilon\alpha)\rho_{G^+}-\varepsilon\alpha\,\rho_{G^-}
    {}+\varepsilon^2Q+\mathcal{O}(\varepsilon^3).
\end{equation}

We next expand the logical GHZ states in the $X$ basis. Denoting by $\ket{x_X}$ the $N$-qubit $X$-basis state associated with the bit string $x$, we obtain
\begin{align}
    \ket{G^+}
    &=\frac{1}{2^{(N-1)/2}}
    \sum_{\substack{x\in\{0,1\}^N\\ |x|\,\mathrm{even}}}\ket{x_X}, \\
    \ket{G^-}
    &=\frac{1}{2^{(N-1)/2}}
    \sum_{\substack{x\in\{0,1\}^N\\ |x|\,\mathrm{odd}}}\ket{x_X}.
\end{align}
Thus, each state is a uniform superposition over $2^{N-1}$ bit strings, with $\ket{G^+}$ supported on the even-parity sector and $\ket{G^-}$ supported on the odd-parity sector. The corresponding density matrices therefore occupy the disjoint even-odd sectors, with matrix elements
\begin{align}
    \bra{x_X}\rho_{G^+}\ket{y_X}
    &=
    \begin{cases}
        2^{-(N-1)}, & |x|\text{ and }|y|\text{ even},\\
        0, & \text{otherwise},
    \end{cases} \\
    \bra{x_X}\rho_{G^-}\ket{y_X}
    &=
    \begin{cases}
        2^{-(N-1)}, & |x|\text{ and }|y|\text{ odd},\\
        0, & \text{otherwise}.
    \end{cases}
\end{align}

The second round projector can be written as
\begin{align}
    \Pi_X^+
    &= \sum_{x\in\{0,1\}^N}
    |x_X\rangle\!\langle x_X|_D \otimes |x_X\rangle\!\langle x_X|_F, \\
    \Phi_X(D,F) := K_X(D\otimes F)K_X^{\dagger}
    &= \sum_{x,y\in\{0,1\}^N}
    \langle x_X|D|y_X\rangle\,
    \langle x_X|F|y_X\rangle\,
    |x_X\rangle\!\langle y_X|, \label{app:projXspectral}
\end{align}
which acts as an entrywise product in the $X$ basis. For two identical input states, the projector $\Pi_X^+$ squares the $X$ basis matrix entries.

The unnormalized output state of the second round, applying $\Pi_X^+$ on two identical copies of Eq.~\eqref{app:input_round2}, is
\begin{equation}
    \tilde\rho_2=\Phi_X(\rho_1,\rho_1),
\end{equation}
which expands to
\begin{equation}
\begin{split}
\tilde\rho_2 ={}&
(1+\varepsilon\alpha)^2\Phi_X(\rho_{G^+},\rho_{G^+})
-2\varepsilon\alpha(1+\varepsilon\alpha)\Phi_X(\rho_{G^+},\rho_{G^-})\\
&+\varepsilon^2\alpha^2\Phi_X(\rho_{G^-},\rho_{G^-})
{}+2\varepsilon^2\Phi_X(\rho_{G^+},Q)+\mathcal{O}(\varepsilon^3).
\end{split}
\end{equation}
From the matrix elements above, $\Phi_X(\rho_{G^\pm},\rho_{G^\pm})=2^{-(N-1)}\rho_{G^\pm}$, $\Phi_X(\rho_{G^+},\rho_{G^-})=0$, and $\Phi_X(\rho_{G^+},Q)=2^{-(N-1)}P_+QP_+$, where $P_+=(I+X^{\otimes N})/2$ projects onto the even-parity $X$ strings. Therefore,
\begin{equation}
\tilde\rho_2 = \frac{1}{2^{N-1}}\left[(1+\varepsilon\alpha)^2\rho_{G^+}
+\varepsilon^2\alpha^2\rho_{G^-}
+2\varepsilon^2P_+QP_+\right]
+\mathcal{O}(\varepsilon^3).
\end{equation}
The success probability of the second round is
\begin{equation}
    p = \frac{(1+\varepsilon\alpha)^2+\varepsilon^2\alpha^2+2\varepsilon^2q}{2^{N-1}}+\mathcal{O}(\varepsilon^3),
\end{equation}
with $q=\mathrm{Tr}(P_+Q)$. After normalization, it yields the output state
\begin{equation}
    \label{app:rho2_normalized}
    \rho_2 = \left[1-\varepsilon^2(\alpha^2+2q)\right]\rho_{G^+}
    +\varepsilon^2\alpha^2\rho_{G^-}
    +2\varepsilon^2P_+QP_++\mathcal{O}(\varepsilon^3).
\end{equation}
To first order, this gives
\begin{equation}
    \rho_2 = \rho_{G^+}+\mathcal{O}(\varepsilon^2).
\end{equation}
This result agrees precisely with Eq.~\eqref{eq:condition_alter}, demonstrating that two consecutive rounds with alternating unitary operations $U_{\mathrm{cxx}}$ and $U_{\mathrm{cxh}}$ eliminate all first-order errors in the GHZ state. Equivalently, the protocol implements successive $Z$- and $X$-parity checks, leaving only corrections of order $\mathcal{O}(\varepsilon^2)$.

The leading correction determines the infidelity after one cycle, $1-\mathcal{F}_{2,X}=\varepsilon^2\left(\alpha^2+2q-2\langle G^+|Q|G^+\rangle\right)+\mathcal{O}(\varepsilon^3)$. Inserting $Q$, the terms containing $p_1$ and $p_2$ cancel, and we obtain
\begin{equation}\label{app:infidelity}
    1-\mathcal{F}_{2,X}=\varepsilon^2\Bigl[\alpha^2+2\!\!\sum_{x\neq0^N,1^N}\!\!\bigl(M_{xx}M_{\bar{x}\bar{x}}+|M_{x\bar{x}}|^2\bigr)\Bigr]
    +\mathcal{O}(\varepsilon^3).
\end{equation}
The first term is the logical phase error that survives the first round, and the sum originates from identical bit-flip patterns in the two copies. For white noise, $\alpha=-2^{1-N}$, and in the sum $M_{xx}=2^{-N}$ and $M_{x\bar{x}}=0$, which gives $1-\mathcal{F}_{2,X}=2^{1-N}\varepsilon^2+\mathcal{O}(\varepsilon^3)$.

\section{Derivation of the action of all-selectable branches} \label{app:all-branch}

In this appendix, we derive the output state up to second order, following the first $Z$ and second $X$ rounds, while accepting $C_Z=\{0^N,1^N\}$ and $C_X=\{m:|m|\ \text{is even}\}$ parity measurement outcomes, respectively.

\subsection{First round: accepting $0^N$ and $1^N$}

The two-copy input $\rho_\textrm{in}=\rho_\mathrm{{G^+}}+\varepsilon M$ expands as
\begin{equation}
    \rho_{\mathrm{in}}\otimes\rho_{\mathrm{in}}
    =
    \rho_\mathrm{{G^+}}\otimes \rho_\mathrm{{G^+}}
    +\varepsilon(\rho_\mathrm{{G^+}}\otimes M+M\otimes \rho_\mathrm{{G^+}})
    {}+\varepsilon^2M\otimes M.
\end{equation}

For each accepted record, write
\begin{equation}
    A_Z^{(m)}
    =
    A_{Z,0}^{(m)}
    +\varepsilon A_{Z,1}^{(m)}
    {}+\varepsilon^2A_{Z,2}^{(m)}.
\end{equation}
On the ideal input, both accepted branches give
\begin{equation}
    A_{Z,0}^{(0^N)}
    =
    A_{Z,0}^{(1^N)}
    =
    \frac{1}{2}\rho_\mathrm{{G^+}}.
\end{equation}

Expanding Eq.~\eqref{eq:allbranches-z-map} to the first-order term,
\begin{equation}
    \langle x|A_{Z,1}^{(m)}|y\rangle
    =
    (\rho_\mathrm{{G^+}})_{xy}M_{\bar{x}\oplus m,\bar{y}\oplus m}
    +
    M_{xy}(\rho_\mathrm{{G^+}})_{\bar{x}\oplus m,\bar{y}\oplus m}.
\end{equation}
For both accepted outcomes $m\in\{0^N,1^N\}$, the first-order contribution $A_{Z,1}^{(m)}$ is entirely supported within the logical GHZ subspace $\mathcal L=\operatorname{span}\{|0^N\rangle,|1^N\rangle\}$. 

Define
\begin{equation}
    \mu_{ab}=\langle a^N|M|b^N\rangle,
    \qquad a,b\in\{0,1\},
    \qquad
    t=\mu_{00}+\mu_{11}.
\end{equation}
In the logical basis $\{|0^N\rangle,|1^N\rangle\}$,
the two first-order branch contributions are
\begin{align}
    A_{Z,1}^{(0^N)}
    &=
    \frac{1}{2}
    \begin{pmatrix}
        t & \mu_{01}+\mu_{10}\\
        \mu_{01}+\mu_{10} & t
    \end{pmatrix},
    \\
    A_{Z,1}^{(1^N)}
    &=
    \begin{pmatrix}
        \mu_{00} & \mu_{01}\\
        \mu_{10} & \mu_{11}
    \end{pmatrix}.
\end{align}
Let us define
\begin{equation}
    B=A_{Z,1}^{(0^N)}+A_{Z,1}^{(1^N)}.
\end{equation}
By Eq.~\eqref{eq:allbranches-z-map}, the second-order contribution summed over both branches is
\begin{equation}
    A_{Z,2}^{C_Z}=\sum_{x,y}M_{xy}\left(M_{\bar{x}\bar{y}}+M_{xy}\right)|x\rangle\langle y|,
\end{equation}
where the second term comes from the $1^N$ branch.
The accepted state and the corresponding success probability are
\begin{align}
    A_Z^{C_Z}
    &=\rho_\mathrm{{G^+}}+\varepsilon B{}+\varepsilon^2A_{Z,2}^{C_Z},\\
    p_Z^{C_Z}
    &=1+2\varepsilon t{}+\varepsilon^2\,\mathrm{Tr}\bigl(A_{Z,2}^{C_Z}\bigr).
\end{align}

After normalization,
\begin{equation}
\begin{split}
    \rho_1
    &=
    \rho_\mathrm{{G^+}}+\varepsilon\Delta{}+\varepsilon^2Q_{\mathrm{ext}}+\mathcal{O}(\varepsilon^3),
    \qquad
    \Delta=B-2t\,\rho_\mathrm{{G^+}},\\
    Q_{\mathrm{ext}}&{}=A_{Z,2}^{C_Z}-\mathrm{Tr}\bigl(A_{Z,2}^{C_Z}\bigr)\rho_\mathrm{{G^+}}-2t\Delta.
\end{split}
\end{equation}

Let us introduce the coefficients
\begin{align}
    \alpha
    &=
    \mu_{01}+\mu_{10}-\mu_{00}-\mu_{11}
    =
    -2\langle G^-|M|G^-\rangle,\\
    \beta
    &=\frac{\mu_{00}-\mu_{11}}{2},\\
    \gamma
    &=\operatorname{Im}\mu_{01}.
\end{align}
Then
\begin{equation}    
    \Delta
    =
    \begin{pmatrix}
        \beta & \alpha+i\gamma\\
        \alpha-i\gamma & -\beta
    \end{pmatrix}_{\{|0^N\rangle,|1^N\rangle\}}.    
\end{equation}
Hence, the first round removes the first-order contributions that lie outside the logical subspace $\mathcal{L}$, but retains logical error within that subspace.

In the GHZ basis $\{|G^+\rangle,|G^-\rangle\}$,
the corresponding state can be written as
\begin{equation}
    \rho_1
    =
    \begin{pmatrix}
        1+\varepsilon\alpha & \varepsilon(\beta-i\gamma)\\
        \varepsilon(\beta+i\gamma) & -\varepsilon\alpha
    \end{pmatrix}_{\{|G^+\rangle,|G^-\rangle\}}
    {}+\varepsilon^2Q_{\mathrm{ext}}+\mathcal{O}(\varepsilon^3).
    \label{appeq:allbranches-first-output}
\end{equation}

\subsection{Second round: accepting all even-parity records}

The matrix elements of the state in Eq.~\eqref{appeq:allbranches-first-output} in the $X$-basis are
\begin{equation}
    \langle x_X|\rho_1|y_X\rangle
    =
    \frac{1}{2^{N-1}}
    \begin{cases}
        1+\varepsilon\alpha,
        & |x|,|y|\ \mathrm{even},\\
        -\varepsilon\alpha,
        & |x|,|y|\ \mathrm{odd},\\
        \varepsilon(\beta-i\gamma),
        & |x|\ \mathrm{even},\ |y|\ \mathrm{odd},\\
        \varepsilon(\beta+i\gamma),
        & |x|\ \mathrm{odd},\ |y|\ \mathrm{even},
    \end{cases}
    {}+\varepsilon^2\langle x_X|Q_{\mathrm{ext}}|y_X\rangle+\mathcal{O}(\varepsilon^3).
    \label{appeq:allbranches-parity-blocks}
\end{equation}

We apply Eq.~\eqref{eq:allbranches-x-map} to two identical copies of $\rho_1$ and sum over $m\in C_X$. If one copy is $\rho_\mathrm{{G^+}}$ and the other is an operator $O$, the sum gives $P_+OP_+$ for $O$ on the data register and $\mathcal{T}(P_+OP_+)$ for $O$ on the flag register, where $P_+=(I+X^{\otimes N})/2$ and $\mathcal{T}(O)=2^{-(N-1)}\sum_{m\in C_X}Z^mOZ^m$ with $Z^m=\bigotimes_iZ_i^{m_i}$. At first order, $P_+\Delta P_+=\mathcal{T}(P_+\Delta P_+)=\alpha\rho_\mathrm{{G^+}}$, so only the even-even block contributes. At second order, two copies of $\Delta$ give $\alpha^2(\rho_\mathrm{{G^+}}+\rho_\mathrm{{G^-}})+[(\beta-i\gamma)^2|G^+\rangle\langle G^-|+\mathrm{h.c.}]$. With $K=P_+Q_{\mathrm{ext}}P_+$, we obtain
\begin{align}
    A_X^{C_X}(\rho_1)
    &=
    (1+2\varepsilon\alpha)\rho_\mathrm{{G^+}}{}+\varepsilon^2\bigl\{\alpha^2(\rho_\mathrm{{G^+}}+\rho_\mathrm{{G^-}})+K+\mathcal{T}(K) \nonumber\\
    &\quad{}+\left[(\beta-i\gamma)^2|G^+\rangle\langle G^-|+\mathrm{h.c.}\right]\bigr\}+\mathcal{O}(\varepsilon^3),\\
    p_X^{C_X}(\rho_1)
    &=
    1+2\varepsilon\alpha{}+2\varepsilon^2\left[\alpha^2+\mathrm{Tr}(K)\right]+\mathcal{O}(\varepsilon^3).
\end{align}
After normalization, the output state after the second round is
\begin{equation}
\begin{split}
    \rho_2
    ={}&
    \rho_\mathrm{{G^+}}{}+\varepsilon^2\bigl\{\alpha^2\rho_\mathrm{{G^-}}-\left[\alpha^2+2\,\mathrm{Tr}(K)\right]\rho_\mathrm{{G^+}}+K+\mathcal{T}(K)\\
    &{}+\left[(\beta-i\gamma)^2|G^+\rangle\langle G^-|+\mathrm{h.c.}\right]\bigr\}+\mathcal{O}(\varepsilon^3).
\end{split}
\end{equation}
To first order, this gives
\begin{equation}
    \rho_2=\rho_\mathrm{{G^+}}+\mathcal{O}(\varepsilon^2),
\end{equation}
as for the strict protocol.

\subsection{Comparison with the strict protocol}

The logical coefficients $\beta$ and $\gamma$ enter $\rho_2$ only through a coherence between $|G^+\rangle$ and $|G^-\rangle$, which does not change the fidelity at second order. Since $\mathcal{T}$ preserves the trace and the $|G^+\rangle$ population, the infidelity after one cycle is
\begin{equation}
    1-\mathcal{F}_{2,X}^{\mathrm{ext}}=\varepsilon^2\Bigl[\alpha^2+\!\!\sum_{x\neq0^N,1^N}\!\!\bigl(M_{xx}M_{\bar{x}\bar{x}}+|M_{x\bar{x}}|^2+M_{xx}^2+M_{x\bar{x}}^2\bigr)\Bigr]+\mathcal{O}(\varepsilon^3).
\end{equation}
Comparison with the strict result in Eq.~\eqref{app:infidelity} yields
\begin{equation}\label{appeq:fidelity-difference}
    \mathcal{F}_{2,X}^{\mathrm{str}}-\mathcal{F}_{2,X}^{\mathrm{ext}}=2\varepsilon^2\!\!\sum_{x\neq0^N,1^N}\!\!\left(\beta_x^2-\gamma_x^2\right)+\mathcal{O}(\varepsilon^3),
    \qquad
    \beta_x=\frac{M_{xx}-M_{\bar{x}\bar{x}}}{2},
    \qquad
    \gamma_x=\operatorname{Im}M_{x\bar{x}},
\end{equation}
where $\beta_x$ and $\gamma_x$ generalize $\beta=\beta_{0^N}$ and $\gamma=\gamma_{0^N}$ to the bit-flip patterns outside the logical subspace. The difference can have either sign and vanishes for GHZ-diagonal inputs, for which $\beta_x=\gamma_x=0$.

\end{appendices}

\bibliography{ghzdist}

\end{document}